\documentclass[aps,twocolumn,longbibliography,nofootinbib]{revtex4-2}

\usepackage{amsmath,amssymb,bm,graphicx}
\usepackage{xcolor}
\usepackage[colorlinks=true,citecolor=black,urlcolor=black,linkcolor=black,bookmarksopen,hypertexnames=false]{hyperref}
\usepackage{comment}

\newcommand{\re}{\mathrm{e}}
\newcommand{\rd}{\mathrm{d}}

\begin{document}

\title{Macroscopic handedness of neutron stars:\\
From magnetic helicity to signed spin-kick correlations via neutrino transport}
\author{Naoki Yamamoto}
\affiliation{Department of Physics, Keio University, Yokohama 223-8522, Japan}

\begin{abstract}
Can the spin and kick of a newborn neutron star reflect the handedness of its internal magnetic field? We show that parity-violating neutrino transport provides a mechanism for converting magnetic handedness into a signed spin-kick correlation. We uncover a geometric connection between magnetic helicity and neutrino-induced spin-kick helicity, defined as the scalar product of the resulting momentum and angular momentum.
In an analytically tractable, optically thin limit, the two helicities are directly proportional to each other, independently of the detailed toroidal field profile. This relation reflects the linkage of poloidal and toroidal magnetic fluxes and is invariant under simultaneous reversal of both field components. A statistical preference for one sign of magnetic helicity can give rise to a nonzero ensemble-averaged spin-kick helicity even for random magnetic polarities. 
At finite optical depth, the correlation instead probes transport-weighted magnetic helicity. Our estimates suggest that this mechanism can make a sizable contribution to the momentum and angular momentum of strongly magnetized neutron stars. We discuss its interplay with other mechanisms and propose diagnostics for supernova simulations. In the longer term, signed spin-kick statistics may offer a new probe of macroscopic handedness in neutron stars.
\end{abstract}
\maketitle

\section{Introduction}
\label{sec:introduction}

Neutron-star (NS) kicks, the recoil velocities that NSs acquire at birth, are a key outcome of core-collapse supernovae (CCSNe). Observations of pulsars have provided evidence for alignment between the spin and velocity axes of NSs~\cite{Noutsos:2012dt,Noutsos:2013ce,Biryukov:2024jqi}, including three-dimensional (3D) alignment in PSR J0538+2817~\cite{Yao:2021}. Understanding the physical origin of this spin-kick alignment remains a long-standing challenge (for a review, see Ref.~\cite{Janka:2025tvf}). An important clue to the underlying physics may lie in whether NSs preferentially move along or opposite to their angular momentum.
Recent 3D CCSN simulations have suggested a tendency toward antialignment between the kick and the angular momentum of the proto-neutron star (PNS)~\cite{Coleman:2022lwr}, although a subsequent study found no statistically significant correlation~\cite{Burrows:2023ffl}.

To quantify any such directional preference, we introduce the spin-kick helicity,
\begin{align}
 {\cal H}_{\rm sk}\equiv\bm P_{\rm NS}\cdot\bm J_{\rm NS},
 \label{eq:Hskdef}
\end{align}
where $\bm P_{\rm NS}$ denotes the momentum of an NS in the progenitor center-of-mass frame and $\bm J_{\rm NS}$ the angular momentum about its own center of mass. Since $\bm P_{\rm NS}$ is a polar vector and $\bm J_{\rm NS}$ is an axial vector, ${\cal H}_{\rm sk}$ is parity odd.%
\footnote{Alignment of the spin and velocity axes is parity even and can arise, e.g., through rotational averaging of a sustained kick~\cite{Lai:2000pk,Wang:2006zia}.} Its ensemble average must vanish if both the initial ensemble and its evolution respect parity.

Weak interactions provide a microscopic source of parity violation, while a helical magnetic field carries macroscopic handedness. Like the signed spin-kick correlation, magnetic helicity is parity odd~\cite{Charbonneau:2009ax}. It is expected to play a key role in the stability~\cite{Braithwaite:2005md,Spruit:2007bt} and long-term evolution~\cite{Pons:2025qzc} of NS magnetic fields. One possible origin of such handedness during core collapse is the chiral plasma instability (CPI)~\cite{Akamatsu:2013pjd,Ohnishi:2014uea,Matsumoto:2022lyb}, which preferentially amplifies magnetic fields of one helicity.

Parity-violating neutrino transport in magnetic fields has long been studied as a possible mechanism for pulsar kicks~\cite{Chugai:1984,Vilenkin:1995um,Lai:1997mm,Arras:1998cv,Arras:1998mv} (see also Refs.~\cite{Kaminski:2014jda,Fukushima:2024cpg}). Previous studies have shown that asymmetric neutrino emission can produce a recoil in a poloidal magnetic field and a torque in a toroidal magnetic field~\cite{Maruyama:2013rt,Suwa:2014zaa}. Chiral radiation transport theory provides a systematic kinetic description of neutrino transport based on the Standard Model~\cite{Yamamoto:2020zrs,Yamamoto:2023okm}.%
\footnote{Reference~\cite{Kuroda:2020pta} included selected parity-violating corrections to neutrino reaction rates in 3D CCSN simulations with magnetic fields, but omitted other quantum corrections associated with neutrino and electron chirality.} In particular, near equilibrium, it yields a neutrino energy current proportional to the magnetic field~\cite{Yamamoto:2021hjs}.

Here, we propose a mechanism by which parity-violating neutrino radiation imprints magnetic handedness on the kick and spin of a newborn NS. We define the neutrino-induced spin-kick helicity as
\begin{align}
 {\cal H}_{\rm sk}^{(\chi\chi)}\equiv\bm P_\chi\cdot\bm J_\chi,
 \label{eq:Hskchichi}
\end{align}
where $\bm P_\chi$ and $\bm J_\chi$ denote the contributions of this mechanism to $\bm P_{\rm NS}$ and $\bm J_{\rm NS}$, respectively, with the subscript $\chi$ indicating the parity-violating magnetic response.
Our first main result is a quantitative relation between ${\cal H}_{\rm sk}^{(\chi\chi)}$ and magnetic helicity. In a homogeneous, optically thin sphere with a uniform poloidal field and an axisymmetric toroidal field, ${\cal H}_{\rm sk}^{(\chi\chi)}$ is proportional to the relative magnetic helicity, independently of the toroidal field profile [Eq.~\eqref{eq:thin_toroidal}]. The signed linkage of poloidal and toroidal magnetic fluxes determines whether the neutrino-induced kick and spin are parallel or antiparallel. For a more general confined field, the relevant quantity is the mutual magnetic helicity between the uniform and confined fields [Eq.~\eqref{eq:thin_relation}]. We also derive the corresponding relation at finite optical depth, where absorption introduces a spatial weight [Eq.~\eqref{eq:full_helicity}].

Our second main result is that neutrino radiation can leave a parity-odd signature in the spin-kick correlations of a population of NSs even when other mechanisms dominate the natal kicks and spins of individual stars. Under magnetic polarity reversal ($\bm B\to-\bm B$), both $\bm P_\chi$ and $\bm J_\chi$ change sign, while ${\cal H}_{\rm sk}^{(\chi\chi)}$ and the magnetic helicity remain unchanged. A population can thus favor one magnetic handedness even if its magnetic field distribution is invariant under this reversal. If other mechanisms produce no parity-odd spin-kick correlations, we have $\langle{\cal H}_{\rm sk}\rangle =\langle{\cal H}_{\rm sk}^{(\chi\chi)}\rangle$. For the optically thin configuration above, a nonzero mean spin-kick helicity then requires a bias toward one sign of the relative magnetic helicity weighted by the neutrino response [Eq.~\eqref{eq:ensemble}]. This opens up the possibility of probing magnetic handedness inside NSs through signed spin-kick statistics.

In Sec.~\ref{sec:transport}, we  derive these relations. In Sec.~\ref{sec:magnitude}, we estimate the neutrino-induced kick and spin from microscopic reaction rates. In Secs.~\ref{sec:total_helicity} and \ref{sec:discussion}, we discuss the total spin-kick helicity and its implications for simulations and observations. 
In Appendix~\ref{sec:chiral_transport}, we review the chiral neutrino transport theory with emphasis on the magnetic response of neutrinos. 
In Appendix~\ref{app:zeeman}, we derive the contribution of nucleon Zeeman shifts to the absorption asymmetries of $\nu_{\rm e}$ and $\bar\nu_{\rm e}$.
We use $\hbar=c=1$ unless stated otherwise, and retain $c$ in the expressions for $\bm P_\chi$ and $\bm J_\chi$ and in the phenomenological estimates. We adopt the metric signature $(+,-,-,-)$ and the convention $\epsilon^{0123}=+1$ in a local inertial frame. In 3D expressions, we do not distinguish between upper and lower Cartesian indices.

\section{Magnetic helicity and neutrino-induced spin-kick helicity}
\label{sec:transport}

The parity-violating response of neutrino radiation to the magnetic field can produce both a force and a torque on the star. Their time integrals are the impulses $\bm P_\chi$ and $\bm J_\chi$, respectively. We calculate them from the escaping neutrino fluxes and relate their scalar product, ${\cal H}_{\rm sk}^{(\chi\chi)}$, to magnetic helicity.

\subsection{Neutrino transport, recoil, and torque}

To isolate the direct response of neutrino radiation to the magnetic field geometry, we consider stationary neutrino transport in a sphere of radius $R$ and volume $V=4\pi R^3/3$. The matter is at rest and has uniform thermodynamic properties. The magnetic field may vary in space, but remains fixed. We assume straight neutrino trajectories and no incident radiation at the surface. We include neutrino emission and absorption in the collision term, but neglect scattering. 

We choose the center of the sphere as the origin and write the position as $\bm r=(x^1,x^2,x^3)$. For a single species, $f(\bm r,\hat{\bm n},E)$ denotes the distribution function of neutrinos with energy $E$ moving in the direction $\hat{\bm n}$. The collision term is $(1-f)R_{\rm e}-f R_{\rm a}$, where $R_{\rm e}$ and $R_{\rm a}$ are the emission and absorption rates. The stationary transfer equation then takes the form
\begin{align}
 \hat{\bm n}\cdot\bm\nabla f
 &=\kappa(\bm r,\hat{\bm n},E)(f_{{\rm eq}}-f),
 \label{eq:transfer}
\end{align}
where $\kappa=(R_{\rm e}+R_{\rm a})/c$ is the opacity and $f_{\rm eq}=R_{\rm e}/(R_{\rm e}+R_{\rm a})$. We focus on the leading magnetic correction to the rates, which is proportional to the pseudoscalar $\hat{\bm n}\cdot\bm B$ (see Appendix~\ref{sec:chiral_transport}). For an isotropic equilibrium distribution, detailed balance fixes $R_{\rm e}/R_{\rm a}=f_{\rm eq}/(1-f_{\rm eq})$ in every direction. Then the two rates have the same fractional magnetic correction. We write
\begin{align}
 \kappa(\bm r,\hat{\bm n},E)
 &=\kappa_{0}(E)[1+\eta_\chi(E)\hat{\bm n}\cdot\bm B(\bm r)],
 \label{eq:opacity}
\end{align}
where $\kappa_0$ is the spatially uniform opacity at $\bm B=\bm 0$ and $\ell_{\rm mfp}=\kappa_0^{-1}$ is the corresponding effective neutrino mean free path. The pseudoscalar coefficient $\eta_\chi$ has dimensions of inverse magnetic field.
We calculate each impulse to first order in $\eta_\chi\bm B$, with $|\eta_\chi\bm B|\ll1$ throughout the source. Of the quantum corrections to neutrino transport, we retain only the magnetic contribution to the opacity. We keep $\eta_\chi$ general here and discuss its microscopic origin in Sec.~\ref{sec:magnetic_correction}.

\begin{figure}[t]
 \centering
\includegraphics[width=0.75\columnwidth]{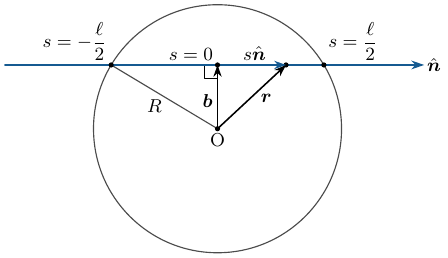}
 \caption{Geometry of a neutrino ray through the emitting sphere. The coordinate $s$ measures the signed distance along the ray from the point closest to the center ${\rm O}$.}
 \label{fig:ray_geometry}
\end{figure}

We first consider neutrinos in a narrow energy interval of width $\Delta E$ centered at $E$. The intensity $I$ is the energy flux in this interval per unit solid angle through a surface perpendicular to the ray, and $I_{\rm eq}$ denotes its equilibrium value. For a single neutrino helicity, we have $I\simeq E^3\Delta E\,f/[(2\pi\hbar)^3c^2]$.
As shown in Fig.~\ref{fig:ray_geometry}, we parametrize the ray inside the sphere by $\bm r=\bm b+s\hat{\bm n}$ ($-\ell/2\leq s\leq\ell/2$). Here, $\bm b$ is the impact parameter vector perpendicular to $\hat{\bm n}$, and $\ell=2\sqrt{R^2-b^2}$ is the chord length. In terms of the intensity,  Eq.~\eqref{eq:transfer} reads $\rd I/\rd s=\kappa(I_{\rm eq}-I)$. Since $I_{\rm eq}$ is constant, integrating this equation with the boundary condition $I(-\ell/2)=0$ yields the outgoing intensity
\begin{align}
 I_{\rm out}&=I_{\rm eq}(1-\re^{-\mathcal T}),\\
 \mathcal T&=\int_{-\ell/2}^{\ell/2}\rd s\,\kappa(\bm r,\hat{\bm n}),
 \label{eq:intensity}
\end{align}
where $\mathcal T$ is the optical depth along the ray, including the magnetic correction. Expanding the exponential to first order in the magnetic part of $\mathcal T$ gives
\begin{align}
 \delta I(\bm b,\hat{\bm n})
 &=I_{\rm eq}\kappa_0\eta_\chi\re^{-\kappa_0\ell}
 \int_{-\ell/2}^{\ell/2}\rd s\,\hat{\bm n}\cdot\bm B(\bm r).
 \label{eq:deltaI}
\end{align}

During the emission interval $\Delta t$, the energy escaping into a solid angle $\rd\Omega$ about the propagation direction $\hat{\bm n}$ is $\Delta t\,\rd\Omega\int_{b<R} \rd^2 b\,I_{\rm out}$, where the integral is over the disk perpendicular to $\hat{\bm n}$. Each unit of escaping energy carries momentum $\hat{\bm n}/c$ and orbital angular momentum $(\bm b\times\hat{\bm n})/c$ about the center of the sphere. By momentum and angular-momentum conservation, the magnetic correction to the radiation produces the opposite impulses on the matter:
\begin{align}
 \bm P_\chi&=-\frac{\Delta t}{c}\int\rd\Omega\int_{b<R}\rd^2 b\,
 \hat{\bm n}\,\delta I,\nonumber\\
 \bm J_\chi&=-\frac{\Delta t}{c}\int\rd\Omega\int_{b<R}\rd^2 b\,
 (\bm b\times\hat{\bm n})\delta I.
 \label{eq:ray_impulses}
\end{align}
We neglect the intrinsic neutrino spin because its magnitude, $\hbar/2$, is much smaller than the typical orbital angular momentum $ER/c$.

Substituting Eq.~\eqref{eq:deltaI} into Eq.~\eqref{eq:ray_impulses}, we can combine the disk and ray integrals into a volume integral using $\rd^2 b\,\rd s=\rd^3 x$ and $\bm b\times\hat{\bm n}=\bm r\times\hat{\bm n}$. To evaluate the angular integral common to both expressions, we introduce the dimensionless tensor
\begin{align}
 W^{ij}(\bm r)&\equiv\frac{3}{4\pi}\int\rd\Omega\,
 \re^{-\kappa_0\ell(\bm r,\hat{\bm n})}n^i n^j,
 \label{eq:W}
\end{align}
where $\ell(\bm r,\hat{\bm n})=2\sqrt{R^2-r^2+(\bm r\cdot\hat{\bm n})^2}$ is the full chord length through $\bm r$ in the direction $\hat{\bm n}$. We choose the normalization so that $W^{ij}\to\delta^{ij}$ in the optically thin limit. By rotational symmetry about $\hat{\bm r}={\bm r}/r$, we can write
\begin{align}
 W^{ij}(\bm r)=w_\perp(r)(\delta^{ij}-\hat r^i\hat r^j)+w_\parallel(r)\hat r^i\hat r^j.
 \label{eq:Wdecomp}
\end{align}
For $\bm B=\bm 0$, the optical depth along a ray is $\mathcal T=\kappa_0\ell$, and its value across the diameter of the sphere is denoted by $\tau\equiv2\kappa_0R$. With $\xi=r/R$ and $\mu=\hat{\bm r}\cdot\hat{\bm n}$, the eigenvalues of $W$ for directions perpendicular and parallel to $\hat{\bm r}$ are, respectively,
\begin{align}
 w_\perp(r)&=\frac34\int_{-1}^{1}\rd\mu\,(1-\mu^2)
 \re^{-\tau\sqrt{1-\xi^2+\xi^2\mu^2}},\nonumber\\
 w_\parallel(r)&=\frac32\int_{-1}^{1}\rd\mu\,\mu^2
 \re^{-\tau\sqrt{1-\xi^2+\xi^2\mu^2}}.
 \label{eq:weights}
\end{align}
Both are positive for finite $\tau$ and tend to unity as $\tau\to0$.

We next express $\bm P_\chi$ and $\bm J_\chi$ in terms of the energy $E_{\rm esc}$ that escapes from the sphere during $\Delta t$. For each propagation direction $\hat{\bm n}$, the luminosity per unit solid angle is the integral of the outgoing intensity over the projected disk perpendicular to $\hat{\bm n}$. Integrating over all directions, we obtain the neutrino luminosity at zeroth order in $\bm B$,
\begin{align}
L_0
&=\int\rd\Omega
\int_{b<R}\rd^2 b\,
I_{\rm eq}(1-\re^{-\kappa_0\ell})
\nonumber\\
&=4\pi^2R^2I_{\rm eq}\Phi(\tau),
\end{align}
where we have introduced the dimensionless function
\begin{align}
\Phi(\tau)
&=2\int_0^1\rd u\,u(1-\re^{-\tau u})
\nonumber\\
&=1-\frac{2}{\tau^2}
[1-(1+\tau)\re^{-\tau}],
\label{eq:phi}
\end{align}
with $u=\ell/(2R)=\sqrt{1-b^2/R^2}$. The function $\Phi(\tau)$ describes the suppression of the luminosity relative to its optically thick limit. 

The correction $\delta I$ in Eq.~\eqref{eq:deltaI} changes sign under $\hat{\bm n}\to-\hat{\bm n}$ along the same chord. The contributions from opposite directions cancel in the total luminosity, so that $E_{\rm esc}=L_0\Delta t$ to first order in $\bm B$. Integrating the emissivity $\kappa_0 I_{\rm eq}$ over the volume and all propagation directions gives the total emitted power $L_{\rm thin}\equiv 4\pi I_{\rm eq}\kappa_0 V$.
In the optically thin limit ($\tau\ll1$), nearly all emitted neutrinos escape, so that $L_0\simeq L_{\rm thin}$. To account for absorption at arbitrary $\tau$, we define the normalization factors
\begin{align}
 \mathcal G(\tau)&\equiv\frac{L_{\rm thin}}{L_0}
 =\frac{2\tau}{3\Phi(\tau)},
 & K&\equiv\frac{E_{\rm esc}\eta_\chi}{3cV}.
 \label{eq:norm}
\end{align}
Since $K\mathcal G=(4\pi/3c)\Delta t\,I_{\rm eq}\kappa_0\eta_\chi$, Eqs.~\eqref{eq:deltaI}, \eqref{eq:ray_impulses}, and \eqref{eq:W} yield
\begin{align}
 \bm P_\chi&=-K\mathcal G\int_V\rd^3 x\,W\bm B,\nonumber\\
 \bm J_\chi&=-K\mathcal G\int_V\rd^3 x\,\bm r\times(W\bm B).
 \label{eq:finite_impulses}
\end{align}
These expressions hold for arbitrary magnetic field profiles and optical depths, provided that $I_{\rm eq}$, $\kappa_0$, and $\eta_\chi$ are spatially uniform.
In particular, $\bm P_\chi$ and $\bm J_\chi$ are proportional to the zeroth and first spatial moments of  $W\bm B$, respectively. This structure allows us to relate the neutrino-induced spin-kick helicity ${\cal H}_{\rm sk}^{(\chi\chi)}$ defined in Eq.~\eqref{eq:Hskchichi} to magnetic helicity. 

\subsection{Relation to magnetic helicity}

We consider a magnetic field $\bm B=\bm B_0+\bm B_{\rm c}$, where $\bm B_0$ is a uniform field and $\bm B_{\rm c}$ is a confined field satisfying $\bm B_{\rm c}\cdot\hat{\bm n}_{\rm s}=0$ on $\partial V$. Here, $\hat{\bm n}_{\rm s}$ is the outward unit normal to $\partial V$ ($\hat{\bm n}_{\rm s}=\hat{\bm r}$ for a sphere).
We choose $\bm A_0=\bm B_0\times\bm r/2$ and write $\bm B_{\rm c}=\bm\nabla\times\bm A_{\rm c}$. The relative magnetic helicity with respect to $\bm B_0$ is~\cite{Berger:1984izr,Finn:1985}
\begin{align}
 H_{\rm rel}\equiv\int_V\rd^3x\,
 (\bm A+\bm A_0)\cdot(\bm B-\bm B_0).
\end{align}
With $\bm A=\bm A_0+\bm A_{\rm c}$, we decompose $H_{\rm rel}$ as
\begin{align}
 H_{\rm rel}&=\int_V\rd^3 x\,(2\bm A_0+\bm A_{\rm c})\cdot\bm B_{\rm c}
 =H_{\rm mut}+H_{\rm self},\nonumber\\
 H_{\rm mut}&\equiv2\int_V\rd^3 x\,\bm A_0\cdot\bm B_{\rm c},\nonumber\\
 H_{\rm self}&\equiv\int_V\rd^3 x\,\bm A_{\rm c}\cdot\bm B_{\rm c},
 \label{eq:mutual}
\end{align}
where $H_{\rm mut}$ is the mutual helicity of $\bm B_0$ and $\bm B_{\rm c}$, and $H_{\rm self}$ is the self-helicity of $\bm B_{\rm c}$.
Both $H_{\rm mut}$ and $H_{\rm self}$ are invariant under the independent gauge transformations
$\bm A_\alpha\to\bm A_\alpha+\bm\nabla\lambda_\alpha$
($\alpha=0,{\rm c}$), since 
$\int_V\rd^3x\,\bm\nabla\lambda_\alpha\cdot\bm B_{\rm c}
 =\int_{\partial V}\rd S\,\lambda_\alpha
 \bm B_{\rm c}\cdot\hat{\bm n}_{\rm s}=0$ for any smooth function
$\lambda_\alpha$.
Substituting $\bm A_0=\bm B_0\times\bm r/2$ into the definition of $H_{\rm mut}$, we obtain
\begin{align}
 H_{\rm mut}
 =\int_V\rd^3 x\,(\bm B_0\times\bm r)\cdot\bm B_{\rm c}
 =\bm B_0\cdot\int_V\rd^3 x\,\bm r\times\bm B_{\rm c}.
 \label{eq:mutual_moment}
\end{align}

To relate $H_{\rm mut}$ to ${\cal H}_{\rm sk}^{(\chi\chi)}$, we separate the contributions of $\bm B_0$ and $\bm B_{\rm c}$ to $\bm P_\chi$ and $\bm J_\chi$.
By spherical symmetry, $\int_V\rd^3x\,W\bm B_0\propto\bm B_0$ and $\int_V\rd^3x\,\bm r\times(W\bm B_0)=\bm 0$. Equation~\eqref{eq:finite_impulses} then becomes
\begin{align}
 \bm P_\chi&=-KV D_P\bm B_0-K\mathcal G\int_V\rd^3 x\,W\bm B_{\rm c},\nonumber\\
 \bm J_\chi&=-K\mathcal G\int_V\rd^3 x\,w_\perp(r)\bm r\times\bm B_{\rm c},
 \label{eq:split_impulses}
\end{align}
where $D_P$ is the recoil factor for $\bm B_0$, given by
\begin{align}
 D_P(\tau)&\equiv\frac{\mathcal G}{3V}\int_V\rd^3 x\,(2w_\perp+w_\parallel)\nonumber\\
 &=\frac{\rd\ln\Phi}{\rd\ln\tau}
 =\frac{2\tau}{\Phi}\int_0^1\rd u\,u^2\re^{-\tau u}.
 \label{eq:DP}
\end{align}
For neutrinos propagating along $\hat{\bm n}$, the optical depth across the diameter changes by $\delta\tau=\tau\eta_\chi\hat{\bm n}\cdot\bm B_0$. 
The logarithmic derivative in Eq.~\eqref{eq:DP} follows from expanding $\Phi(\tau+\delta\tau)$ to first order in $\delta\tau$. Only $w_\perp$ enters $\bm J_\chi$ because $\bm r\times\hat{\bm r}={\bm 0}$.

Comparing Eqs.~\eqref{eq:mutual_moment} and \eqref{eq:split_impulses}, we define the transport-weighted mutual helicity as
\begin{align}
 \tilde H_{\rm mut}(\tau)&\equiv \mathcal G(\tau)\bm B_0\cdot
 \int_V\rd^3 x\,w_\perp(r)\bm r\times\bm B_{\rm c}.
 \label{eq:weighted_helicity}
\end{align}
This quantity is gauge invariant and reduces to the mutual magnetic helicity in the optically thin limit. At finite optical depth, it depends not only on the linkage of magnetic fluxes but also on their spatial distribution through the transport weight $w_\perp(r)$.
Taking the scalar product of $\bm P_\chi$ and $\bm J_\chi$ in Eq.~\eqref{eq:split_impulses}, we obtain
\begin{align}
 {\cal H}_{\rm sk}^{(\chi\chi)}&=
 \frac{E_{\rm esc}^2\eta_\chi^2}{9c^2V}D_P(\tau)\tilde H_{\rm mut}(\tau)
 +\Delta_{\rm c},\nonumber\\
 \Delta_{\rm c}&\equiv(K\mathcal G)^2\!\left(\int_V\!\rd^3 x\,W\bm B_{\rm c}\right)
 \mathbin{\cdot}\left(\int_V\!\rd^3 x\,w_\perp\bm r\times\bm B_{\rm c}\right).
 \label{eq:full_helicity}
\end{align}
The first term connects the recoil from $\bm B_0$ to the torque from $\bm B_{\rm c}$. The second term, $\Delta_{\rm c}$, accounts for the net recoil that $\bm B_{\rm c}$ itself can generate at finite optical depth. If that recoil vanishes or is perpendicular to the torque, $\Delta_{\rm c}=0$, then the relation simplifies to
\begin{align}
 {\cal H}_{\rm sk}^{(\chi\chi)}=
 \frac{E_{\rm esc}^2\eta_\chi^2}{9c^2V}D_P(\tau)\tilde H_{\rm mut}(\tau).
 \label{eq:finite_relation}
\end{align}

In cylindrical coordinates $(\varpi,\phi,z)$, we consider a uniform poloidal field $\bm B_0=B_{\rm p}\hat{\bm z}$ and an axisymmetric toroidal field $\bm B_{\rm c}=B_\phi(\varpi,z)\hat{\bm\phi}$ with an arbitrary profile. Since $\bm B_{\rm c}\cdot\hat{\bm r}=0$, we have $W\bm B_{\rm c}=w_\perp(r)\bm B_{\rm c}$. Its azimuthal integral vanishes because $\int_0^{2\pi}\rd\phi\,\hat{\bm\phi}={\bm 0}$. Hence, $\Delta_{\rm c}=0$, and Eq.~\eqref{eq:finite_relation} holds for all $\tau$, with
\begin{align}
 \tilde H_{\rm mut}(\tau)
 =\mathcal G B_{\rm p}\int_V\rd^3 x\,
 w_\perp(r)\varpi B_\phi.
 \label{eq:toroidal_weight}
\end{align}
The recoil and torque lie along the $z$ axis and are parallel for $\tilde H_{\rm mut}>0$ and antiparallel for $\tilde H_{\rm mut}<0$.

\subsection{Profile independence in the optically thin limit}
\label{sec:thin}

In the optically thin limit $\tau=2R/\ell_{\rm mfp}\ll1$, neutrinos escape with negligible absorption, preserving the emission anisotropy induced by parity-violating weak interactions.
Since $W^{ij}\to\delta^{ij}$, $\mathcal G\to1$, and $D_P\to1$, Eq.~\eqref{eq:finite_impulses} becomes
\begin{align}
 \bm P_\chi&=-K\int_V\rd^3 x\,\bm B,\nonumber\\
 \bm J_\chi&=-K\int_V\rd^3 x\,\bm r\times\bm B.
 \label{eq:thin^impulses}
\end{align}
In this case, the confined field $\bm B_{\rm c}$ cannot give a net recoil, even if it is neither axisymmetric nor toroidal. Indeed, using $\bm\nabla\cdot\bm B_{\rm c}=0$,  we have
\begin{align}
 \int_V\rd^3x\,B_{\rm c}^i
 =\int_V\rd^3x\,\partial_j(x^i B_{\rm c}^j)
 =\int_{\partial V}\rd S\,x^i
 (\bm B_{\rm c}\cdot\hat{\bm n}_{\rm s})=0,
\end{align}
where the last equality follows from the boundary condition $\bm B_{\rm c}\cdot\hat{\bm n}_{\rm s}=0$. Hence, $\Delta_{\rm c}\to0$. Since $\tilde H_{\rm mut}\to H_{\rm mut}=H_{\rm rel}-H_{\rm self}$, Eq.~\eqref{eq:full_helicity} reduces to
\begin{align}
 {\cal H}_{\rm sk}^{(\chi\chi)}=
 \frac{E_{\rm esc}^2\eta_\chi^2}{9c^2V}(H_{\rm rel}-H_{\rm self}).
 \label{eq:thin_relation}
\end{align}
This relation holds for an emitting region of arbitrary shape, provided that the emission response to the magnetic field is spatially uniform.

For the axisymmetric toroidal field above, one can choose $\bm A_{\rm c}=-\hat{\bm z}\int_0^\varpi\rd\varpi'\,B_\phi(\varpi',z)$, so that $\bm A_{\rm c}\cdot\bm B_{\rm c}=0$ and $H_{\rm self}=0$. We then arrive at the simple relation
\begin{align}
 {\cal H}_{\rm sk}^{(\chi\chi)}=
 \frac{E_{\rm esc}^2\eta_\chi^2}{9c^2V}H_{\rm rel}.
 \label{eq:thin_toroidal}
\end{align}

To understand the geometric origin of Eq.~\eqref{eq:thin_toroidal}, consider a thin ring of radius $\varpi$ at height $z$ with volume $\rd V=2\pi\varpi\,\rd\varpi\,\rd z$. This ring carries a signed toroidal flux $\rd\Phi_{\rm t}=B_\phi\,\rd\varpi\,\rd z$ and encircles a poloidal flux $\Phi_{\rm p}=\pi\varpi^2B_{\rm p}$. From Eq.~\eqref{eq:mutual_moment}, we have
\begin{align}
 H_{\rm rel}
 =B_{\rm p}\int_V\rd^3x\,\varpi B_\phi
 =2\int\Phi_{\rm p}\,\rd\Phi_{\rm t},
 \label{eq:fluxlinkage}
\end{align}
which measures the signed linkage of the poloidal and toroidal magnetic fluxes.
We now consider the recoil forces acting on the same ring. Since the local recoil force density is proportional to $\bm B$, the uniform poloidal field produces a net recoil along the $z$ axis.
The toroidal forces on opposite sides of the ring cancel, but their torques about the $z$ axis add, giving $\rd J_{\chi,z}=-K\varpi B_\phi\,\rd V$. Since $2\Phi_{\rm p}\,\rd\Phi_{\rm t}=B_{\rm p}\varpi B_\phi\,\rd V$, each ring contributes to the angular momentum and magnetic helicity with the same spatial weight.

\begin{figure}[t]
  \centering
  \includegraphics[width=\columnwidth]{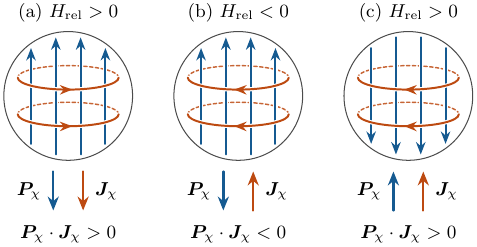}
  \caption{Magnetic handedness and neutrino-induced spin-kick helicity in the optically thin limit. Blue lines and orange loops represent the poloidal and toroidal magnetic fields, respectively.  The arrows below each sphere indicate the directions of $\bm P_\chi$ and $\bm J_\chi$ for $\eta_\chi>0$.}
  \label{fig:spin_kick}
\end{figure}

Figure~\ref{fig:spin_kick} illustrates the geometric content of Eq.~\eqref{eq:thin_toroidal}. In Fig.~\ref{fig:spin_kick}(a), $H_{\rm rel}>0$ and $\bm P_\chi$ is parallel to $\bm J_\chi$.
Reversing only the toroidal field changes the sign of $\bm J_\chi$ while leaving $\bm P_\chi$ unchanged, so that both $H_{\rm rel}$ and ${\cal H}_{\rm sk}^{(\chi\chi)}$ change sign [Fig.~\ref{fig:spin_kick}(b)]. Reversing the entire magnetic field in Fig.~\ref{fig:spin_kick}(a) reverses both $\bm P_\chi$ and $\bm J_\chi$, leaving both helicities unchanged [Fig.~\ref{fig:spin_kick}(c)]. This invariance under magnetic polarity reversal has an important statistical implication. Even if the magnetic polarity is random, the neutrino-induced spin-kick helicity can have a nonzero ensemble average, provided that the magnetic helicity has a statistical preference for one sign. Therefore, the weak interaction enables the transfer of handedness, while the magnetic field geometry determines its sign.

\subsection{Effects of finite optical depth}
\label{sec:finite}

At finite optical depth, $H_{\rm mut}$ is replaced by the weighted mutual helicity $\tilde H_{\rm mut}$ given by Eq.~\eqref{eq:toroidal_weight}. Since $\mathcal G$, $D_P$, and $w_\perp$ are positive, Eq.~\eqref{eq:finite_relation} implies that ${\cal H}_{\rm sk}^{(\chi\chi)}$ and $H_{\rm rel}$ have the same sign if $B_{\rm p}B_\phi$ has a definite sign throughout the volume. In a homogeneous sphere, $w_\perp(r)$ increases with $r$ because the chord length decreases with $r$ at fixed $\mu$. Absorption then suppresses the torque from the inner layers more strongly than that from the outer layers. If these torques have opposite signs, increasing $\tau$ can reverse the net torque without changing the direction of the recoil, thereby reversing the sign of ${\cal H}_{\rm sk}^{(\chi\chi)}$.

To derive analytic expressions for the recoil and torque factors, we consider the simple magnetic field configuration
\begin{align}
 \bm B=B_{\rm p}\hat{\bm z}+\frac{B_{\rm t}}{R}\hat{\bm z}\times\bm r,
 \label{eq:field}
\end{align}
where $B_{\rm p}$ and $B_{\rm t}$ are signed amplitudes. Here, $B_{\rm t}$ is the toroidal field at the equator on the surface. Using $\int_V\rd^3x\,\varpi^2=2VR^2/5$ in Eq.~\eqref{eq:mutual_moment}, we find $H_{\rm rel}=2VRB_{\rm p}B_{\rm t}/5$. We define the dimensionless opacity asymmetries $a_{\rm p}=\eta_\chi B_{\rm p}$ and $a_{\rm t}=\eta_\chi B_{\rm t}$. Along each ray, $\eta_\chi\hat{\bm n}\cdot\bm B=a_{\rm p} n_z+a_{\rm t} q/R$ is constant, where $q=(\bm b\times\hat{\bm n})_z$. Equation~\eqref{eq:deltaI} then reduces to $\delta I=I_{\rm eq}\kappa_0\ell\re^{-\kappa_0\ell}(a_{\rm p} n_z+a_{\rm t} q/R)$.

The disk integral of $q$ vanishes by symmetry. The luminosity per unit solid angle and the total reaction momentum are then
\begin{align}
 \frac{\rd L}{\rd\Omega}&=\frac{L_0}{4\pi}[1+a_{\rm p} D_P(\tau)n_z],
 \label{eq:angularluminosity}\\
 P_{\chi,z}&=-\frac{E_{\rm esc}}{3c}a_{\rm p}D_P(\tau).
 \label{eq:integratedP}
\end{align}
The factor $1/3$ arises from angular averaging, $\int\rd\Omega\,n_z^2=4\pi/3$, and $D_P(\tau)$ accounts for the suppression due to absorption.
For $\bm J_\chi$, each ray is weighted by its $z$ component of orbital angular momentum per unit energy, $q/c$. The azimuthal average of $q^2$ at fixed $b$ is $b^2(1-n_z^2)/2$. Inserting this into Eq.~\eqref{eq:ray_impulses} and using $u=\ell/(2R)$, we have
\begin{align}
 J_{\chi,z}&=-\frac{2E_{\rm esc}R}{15c}a_{\rm t}D_J(\tau),
 \label{eq:integratedJ}\\
 D_J(\tau)&\equiv\frac{5\tau}{\Phi(\tau)}\int_0^1\rd u\,u^2(1-u^2)\re^{-\tau u}.
 \label{eq:DJ}
\end{align}
For this profile, $\tilde H_{\rm mut}=D_JH_{\rm rel}$, so Eq.~\eqref{eq:finite_relation} becomes
\begin{align}
 {\cal H}_{\rm sk}^{(\chi\chi)}=
 \frac{E_{\rm esc}^2\eta_\chi^2}{9c^2V}D_PD_J H_{\rm rel}.
 \label{eq:example_relation}
\end{align}
This is the finite-depth version of Eq.~\eqref{eq:thin_toroidal} for Eq.~\eqref{eq:field}.

For $\tau\ll1$, $D_P,D_J\to1$, while for $\tau\gg1$, $D_P\simeq4/\tau^2$ and $D_J\simeq10/\tau^2$. In the latter limit, the intensity approaches its direction-independent equilibrium value, consistent with the detailed-balance argument of Refs.~\cite{Arras:1998cv,Arras:1998mv}. In a homogeneous sphere, the dominant contribution comes from grazing rays with $\tau u\sim1$. Since the projected area element is proportional to $u\,\rd u$, the fraction of the disk occupied by these rays scales as $\tau^{-2}$.

Equations~\eqref{eq:angularluminosity} and \eqref{eq:integratedJ} show that a purely toroidal field can exert a torque even when $\rd L/\rd\Omega$ is isotropic to first order in $\bm B$. Since both $q$ and $\delta I$ change sign across the projected $z$ axis, contributions from opposite sides of the disk cancel in the luminosity but add in the angular momentum flux. 
%The conventional ray-by-ray approximation would miss this torque because it assumes axial symmetry of the neutrino momentum distribution about the local radial direction.

\section{Microscopic origin and magnitude of the magnetic response}
\label{sec:magnitude}

\subsection{Magnetic corrections to neutrino reaction rates}
\label{sec:magnetic_correction}

To estimate the magnitude of the neutrino-induced spin-kick helicity ${\cal H}_{\rm sk}^{(\chi\chi)}$, we relate the response coefficient $\eta_\chi$ in Eq.~\eqref{eq:opacity} to the microscopic weak interaction.
We focus on charged-current emission and absorption (see Appendix~\ref{sec:chiral_transport} for the formulation of chiral neutrino transport). By detailed balance, we can determine $\eta_\chi$ from the absorption rate alone.

For $\nu_{\rm e}+{\rm n}\leftrightarrow{\rm p}+{\rm e}^-$, Ref.~\cite{Yamamoto:2021hjs} obtained a magnetic correction at order $1/m_{\rm N}$ in the nonrelativistic nucleon expansion, where $m_{\rm N}$ is the nucleon mass. 
In the matter rest frame, $p_\mu B^\mu=-E\hat{\bm n}\cdot\bm B$. Taking the ratio of the magnetic correction to the parity-even rate in Eq.~\eqref{eq:RB_rates}, we obtain
\begin{align}
 a_{\rm rec}&\equiv\eta_{\rm rec}B
 \simeq-\frac{eB}{2m_{\rm N}E},\nonumber\\
 |a_{\rm rec}|&\simeq3.2\times10^{-3}
 \left(\frac{B}{10^{16}\,{\rm G}}\right)
 \left(\frac{10\,{\rm MeV}}{E}\right),
 \label{eq:recoilcoefficient}
\end{align}
where $B=|\bm B|$ and $\eta_{\rm rec}$ denotes the nucleon recoil contribution to $\eta_\chi$. Its small magnitude reflects the $1/m_{\rm N}$ suppression. 

Larger corrections can arise from the Landau-level structure of electrons and positrons and from nucleon spin polarization~\cite{Arras:1998mv}. The corresponding absorption asymmetries for $\nu_{\rm e}$ and $\bar\nu_{\rm e}$ are denoted by $a_+$ and $a_-$, respectively. We assume nondegenerate nucleons and ultrarelativistic charged leptons and neglect final-state Pauli blocking of electrons and positrons. To first order in $B$, we obtain%
\footnote{We find an additional factor of two in the terms proportional to $T/E_\pm$ compared with Eqs.~(5.39) and (5.48) of Ref.~\cite{Arras:1998mv}, as shown in Appendix~\ref{app:zeeman}.}
\begin{align}
 a_+&=a_{{\rm LLL},+}+q_{\rm n}
 -\frac{2T}{E_+}(q_{\rm n}+q_{\rm p}),\nonumber\\
 a_-&=a_{{\rm LLL},-}-q_{\rm p}
 +\frac{2T}{E_-}(q_{\rm n}+q_{\rm p}).
 \label{eq:AL_asymmetry}
\end{align}
where $E_\pm=E\pm Q$ are the electron and positron energies, respectively, at leading order in $1/m_{\rm N}$, $Q=m_{\rm n}-m_{\rm p}\simeq1.29$ MeV is the neutron-proton mass difference, and $T$ is the matter temperature. The coefficients are
\begin{align}
 a_{{\rm LLL},\pm}&=\frac{g_{\rm V}^2-g_{\rm A}^2}{2C}
 \frac{eB}{E_\pm^2},
 \label{eq:LLLcoefficient}\\
 q_{\rm n,p}&=\frac{2g_{\rm A}(g_{\rm A}\pm g_{\rm V})}{C}
 \frac{\mu_{\rm n,p}^{\rm mag}B}{T},
 \label{eq:polarizationcoefficient}
\end{align}
with $C=g_{\rm V}^2+3g_{\rm A}^2$, $g_{\rm V}=1$, $g_{\rm A}=1.26$, and nucleon magnetic moments $\mu_{\rm n}^{\rm mag}=-1.91\mu_{\rm N}$ and  $\mu_{\rm p}^{\rm mag}=2.79\mu_{\rm N}$, where $\mu_{\rm N}=e/(2m_{\rm N})$. 
The terms $a_{{\rm LLL},\pm}$ originate from the lowest Landau level, which admits only one spin state. They scale as $eB/E_\pm^2$ and have the same sign for $\nu_{\rm e}$ and $\bar\nu_{\rm e}$.
The terms $q_{\rm n,p}$ arise from nucleon spin polarization and scale as $\mu_{\rm N}B/T$. Since $\mu_{\rm n}^{\rm mag}$ and $\mu_{\rm p}^{\rm mag}$ have opposite signs, the leading terms $q_{\rm n}$ and $-q_{\rm p}$ also have the same sign. 
The last terms in Eq.~\eqref{eq:AL_asymmetry} arise from the change in charged-lepton phase space due to the nucleon Zeeman shifts.

\subsection{Estimates of the neutrino-induced kick and spin}

For the magnetic geometry of Eq.~\eqref{eq:field}, we estimate the recoil velocity $\bm v_\chi=\bm P_\chi/M_{\rm NS}$ and the angular velocity $\bm\Omega_{\chi,{\rm f}}=\bm J_\chi/I_{\rm f}$ that the radiation alone would generate if the star subsequently contracts without losing angular momentum and rotates nearly rigidly. Here, $M_{\rm NS}$ and $I_{\rm f}$ are the NS mass and the final moment of inertia, respectively. From Eqs.~\eqref{eq:integratedP} and
\eqref{eq:integratedJ}, we find
\begin{align}
 |v_\chi|&\simeq120\,{\rm km\,s^{-1}}\,D_P
 \left(\frac{E_{\rm esc}}{3\times10^{53}\,{\rm erg}}\right)\nonumber\\
 &\quad\times\left(\frac{|a_{\rm p}|}{0.01}\right)
 \left(\frac{1.4M_\odot}{M_{\rm NS}}\right),
 \label{eq:velocitybudget}\\
 |\Omega_{\chi,{\rm f}}|&\simeq40\,{\rm s}^{-1}\,D_J
 \left(\frac{E_{\rm esc}}{3\times10^{53}\,{\rm erg}}\right)\nonumber\\
 &\quad\times\left(\frac{|a_{\rm t}|}{0.01}\right)
 \left(\frac{R}{30\,{\rm km}}\right)
 \left(\frac{10^{45}\,{\rm g\,cm^2}}{I_{\rm f}}\right).
 \label{eq:spinbudget}
\end{align}
For multiple neutrino species and energy bins labeled by $i$, we sum the momenta and angular momenta separately before taking their scalar product.
For the magnetic field in Eq.~\eqref{eq:field}, the resulting momentum and angular momentum are proportional to $S_P$ and $S_J$, respectively, where
\begin{align}
 S_X&\equiv\sum_i E_{{\rm esc},i}\eta_{\chi,i}D_X(\tau_i),
 \qquad X=P,J.
 \label{eq:spectral_moments}
\end{align}
The neutrino-induced spin-kick helicity then becomes
\begin{align}
 {\cal H}_{\rm sk}^{(\chi\chi)}
 &=\frac{S_P S_J}{9c^2V}H_{\rm rel}.
 \label{eq:spectral_product}
\end{align}

For illustration, we take a common neutrino energy $E=10$ MeV and equal escaping energies $E_{{\rm esc},+}=E_{{\rm esc},-}=5\times10^{52}\,{\rm erg}$ for $\nu_{\rm e}$ and $\bar\nu_{\rm e}$. We set $\tau=1$ for both species, independently of the escaping energies. We take $T=3$ MeV, $R=30$ km, $M_{\rm NS}=1.4M_\odot$, $I_{\rm f}=10^{45}\,{\rm g\,cm^2}$, and $B_{\rm p}=B_{\rm t}=10^{16}\,{\rm G}$. 
Extrapolating Eq.~\eqref{eq:AL_asymmetry} to $B=10^{16}\,{\rm G}$, we find $a_+\simeq-0.035$ and $a_-\simeq-0.054$. Both the recoil and the torque are then proportional to the mean asymmetry $(a_++a_-)/2\simeq-0.045$. With $D_P(1)\simeq0.68$ and $D_J(1)\simeq0.77$, we obtain $|v_\chi|\simeq120\,{\rm km\,s^{-1}}$ and a rotation period after contraction of $P_{\chi,{\rm f}}\equiv2\pi/|\Omega_{\chi,{\rm f}}|\simeq0.14\,{\rm s}$.%
\footnote{Neutrino emission during cooling can increase this period by carrying away angular momentum~\cite{Epstein:1978md,Henriksen:1978}.}
For comparison, the correction in Eq.~\eqref{eq:recoilcoefficient} alone gives a recoil of about $4\,{\rm km\,s^{-1}}$ for $\nu_{\rm e}$. The former recoil scale is comparable to the neutrino kicks due to ordinary emission asymmetries in recent 3D CCSN simulations~\cite{Janka:2024xbp}.

For reference, we take $\bm P_0$ and $\bm J_0$ to correspond to a kick of $300\,{\rm km\,s^{-1}}$ and a rotation period of $0.1\,{\rm s}$ for the same $M_{\rm NS}$ and $I_{\rm f}$.
Since $\bm P_\chi$ and $\bm J_\chi$ both lie along the $z$ axis, the weak-field estimate yields
\begin{align}
 \frac{|{\cal H}_{\rm sk}^{(\chi\chi)}|}{|\bm P_0||\bm J_0|}
 &\simeq\frac{120\,{\rm km\,s^{-1}}}{300\,{\rm km\,s^{-1}}}
 \frac{0.1\,{\rm s}}{0.14\,{\rm s}}\sim0.3.
 \label{eq:helicity_budget_ratio}
\end{align}
This estimate suggests that the neutrino-induced spin-kick helicity can be sizable in an individual strongly magnetized NS even when other mechanisms dominate its kick and spin.%
\footnote{Since $eB/E_-^2\simeq0.78$ for these parameters, we also use the charged-current rates of Ref.~\cite{Duan:2005fc} without expanding in $B$. We obtain a recoil speed of $110\,{\rm km\,s^{-1}}$ and a rotation period of $0.16\,{\rm s}$.}

In a realistic PNS, neutrinos streaming outward from the hot interior can have $f>f_{\rm eq}$ in cooler outer layers. As Eq.~\eqref{eq:transfer} shows, an increase in opacity then reduces the outgoing intensity, reversing the sign of the local response found in the homogeneous sphere. A quantitative prediction requires accounting for gradients in temperature, density, and composition, neutrino scattering, and the evolution of the magnetic field during cooling.

\section{Total spin-kick helicity and ensemble averages}
\label{sec:total_helicity}

\subsection{Neutrino radiation contribution to the total helicity}

Equation~\eqref{eq:full_helicity} relates the neutrino-induced spin-kick helicity ${\cal H}_{\rm sk}^{(\chi\chi)}$ to magnetic helicity for a given magnetic field configuration in a homogeneous emitting sphere. However, in a real star, asymmetric ejecta, accretion, gravitational forces, and progenitor rotation can contribute to its total momentum and angular momentum. 
To isolate the direct response, we keep the matter distribution and magnetic field fixed and evaluate both $\bm P_\chi$ and $\bm J_\chi$ to first order in $\bm B$. We then write $\bm P_{\rm NS}=\bm P_0+\bm P_\chi$ and $\bm J_{\rm NS}=\bm J_0+\bm J_\chi$, where $\bm P_0$ and $\bm J_0$ are the values in the absence of the magnetic parity-violating response. Inserting these expressions into Eq.~\eqref{eq:Hskdef}, we obtain
\begin{align}
 {\cal H}_{\rm sk}&=\bm P_0\cdot\bm J_0+\bm P_\chi\cdot\bm J_0
 +\bm P_0\cdot\bm J_\chi+{\cal H}_{\rm sk}^{(\chi\chi)}.
 \label{eq:decomposition}
\end{align} 
If the ensemble is invariant under $\bm B\to-\bm B$ at fixed $\bm P_0$ and $\bm J_0$, the two mixed terms vanish on average. We further assume that conventional kick and spin mechanisms do not produce net spin-kick helicity $\langle\bm P_0\cdot\bm J_0\rangle=0$. This is expected if the matter flows responsible for the kick and spin are statistically parity symmetric and magnetic stresses have little effect on their evolution.

Under these assumptions, $\langle{\cal H}_{\rm sk}\rangle=\langle{\cal H}_{\rm sk}^{(\chi\chi)}\rangle$. In the optically thin limit, Eq.~\eqref{eq:thin_toroidal} then implies
\begin{align}
 \langle {\cal H}_{\rm sk}\rangle
 =\left\langle\frac{E_{\rm esc}^2\eta_\chi^2}{9c^2V}H_{\rm rel}\right\rangle.
 \label{eq:ensemble}
\end{align}
The coefficient remains inside the ensemble average because it can vary from star to star and may be correlated with $H_{\rm rel}$. Therefore, the sign of $\langle{\cal H}_{\rm sk}\rangle$ reflects that of the mean relative magnetic helicity weighted by the neutrino response, offering a possible indirect probe of magnetic handedness inside NSs.

In general, other mechanisms can also contribute to the ensemble average. For example, second-order changes in the momenta contribute $\bm P_0\cdot\bm J^{(2)}+\bm P^{(2)}\cdot\bm J_0$ at the same order as $\bm P_\chi\cdot\bm J_\chi$. Nevertheless, a nonzero $\langle{\cal H}_{\rm sk}\rangle$ would reveal macroscopic handedness in the NS population, which cannot arise from parity-conserving dynamics with parity-symmetric initial conditions.

\subsection{Signed and unsigned spin-kick correlations}

For comparison with observations, we use the kick velocity $\bm v_{\rm kick}=\bm P_{\rm NS}/M_{\rm NS}$ in the progenitor center-of-mass frame. For a final NS in nearly rigid rotation, $\bm J_{\rm NS}\simeq I_{\rm NS}\bm\Omega$, where $I_{\rm NS}$ is its moment of inertia about the spin axis. Its spin-kick helicity is then
\begin{align}
 {\cal H}_{\rm sk}^{\rm obs}&=M_{\rm NS}I_{\rm NS}v_{\rm kick}\Omega h_{\rm sk},
 \label{Hskobs}\\
 h_{\rm sk}&\equiv\hat{\bm P}_{\rm NS}\cdot\hat{\bm J}_{\rm NS}.
 \label{eq:hskdef}
\end{align}
The definition of $h_{\rm sk}$ also applies to differential rotation. 

To characterize the relative orientation of the spin and kick, we use the first two Legendre moments of
$h_{\rm sk}$,
\begin{align}
 A_1&\equiv\langle h_{\rm sk}\rangle,\qquad
 A_2\equiv\frac12\langle3h_{\rm sk}^2-1\rangle.
 \label{eq:A1A2}
\end{align}
The parity-odd moment $A_1$ distinguishes parallel from antiparallel kicks, while the parity-even moment $A_2$ measures the alignment of the spin and velocity axes. Both moments vanish for isotropic relative orientations. On the other hand, an equal mixture of parallel and antiparallel kicks gives $A_1=0$ and $A_2=1$. The moment $A_1$ depends only on the relative orientation of the spin and kick, whereas $\langle{\cal H}_{\rm sk}\rangle$ also weights each star by $|\bm P_{\rm NS}|\,|\bm J_{\rm NS}|$.
The two quantities can have opposite signs if, e.g., the preferred magnetic handedness depends on the strength of the poloidal or toroidal field.

\subsection{Momentum and angular-momentum balance}

The general time evolution of ${\cal H}_{\rm sk}$ can be formulated without assuming a specific source mechanism. We work in the inertial center-of-mass frame of the progenitor and use $c=1$ in the following. We consider a time-dependent PNS volume $V_{\rm NS}(t)$, with instantaneous center of mass $\bm X_{\rm NS}$. Its symmetric energy-momentum tensor $T_{\rm NS}^{\mu\nu}$ includes the contributions of matter, electromagnetic fields, and all neutrinos within the volume. 
We write the momentum and intrinsic angular momentum of the NS as
\begin{align}
 P_{\rm NS}^i&=\int_{V_{\rm NS}}\rd^3 x\,T_{\rm NS}^{0i}(x),
 \label{PfromT}\\
 J_{\rm NS}^i&=\epsilon^{ijk}\int_{V_{\rm NS}}\rd^3 x\,
 (x-X_{\rm NS})^j T_{\rm NS}^{0k}(x).
 \label{eq:JfromT}
\end{align}
Taking the ensemble average of their scalar product gives
\begin{align}
 \langle{\cal H}_{\rm sk}\rangle
 &=\epsilon^{ijk}\biggl\langle\int_{V_{\rm NS}}\rd^3 x
 \int_{V_{\rm NS}}\rd^3 y\nonumber\\
 &\quad\times(y-X_{\rm NS})^j T_{\rm NS}^{0i}(x)
 T_{\rm NS}^{0k}(y)\biggr\rangle.
 \label{eq:HskTT}
\end{align}
Both $V_{\rm NS}$ and $\bm X_{\rm NS}$ may vary across the ensemble. The spin-kick helicity is independent of the choice of origin for angular momentum, since a shift by $\bm d$ changes $\bm J_{\rm NS}$ by $-\bm d\times\bm P_{\rm NS}$, which is perpendicular to $\bm P_{\rm NS}$.

To see how the mean spin-kick helicity in Eq.~\eqref{eq:HskTT} builds up during NS formation, we apply momentum and angular-momentum conservation to the moving volume $V_{\rm NS}(t)$. We use $a$ to label the contributions of matter, radiation, electromagnetic fields, and Newtonian gravity ($a=g$) to the momentum flux through the moving boundary $\partial V=\partial V_{\rm NS}$.%
\footnote{For gravity, we use the symmetric stress tensor
\[
 \Pi_g^{ij}=\frac{1}{4\pi G_{\rm N}}\left[
 (\partial_i\Phi_g)(\partial_j\Phi_g)
 -\frac{1}{2}\delta^{ij}|\bm\nabla\Phi_g|^2\right],
\]
where $G_{\rm N}$ is Newton's constant and $\Phi_g$ is the gravitational potential of the star and its surroundings. For a mass density $\rho$, Poisson's equation gives $\partial_j\Pi_g^{ij}=\rho\partial_i\Phi_g$.
In this Newtonian formulation, the gravitational field carries no momentum density, so $\Pi_g^{ij}$ contains no term proportional to the boundary velocity.}
For $a\ne g$, the momentum flux tensor relative to the moving boundary is
\begin{align}
 \Pi_a^{ij}\equiv T_a^{ij}-v_{\rm s}^j T_a^{0i},
 \label{eq:relativeflux}
\end{align}
where $\bm v_{\rm s}$ is the local velocity of the boundary. The second term accounts for the momentum swept by the moving surface.

We define the outward fluxes of momentum and angular momentum about $\bm X_{\rm NS}$ by
\begin{align}
 {\cal F}_{P,a}^i&\equiv\int_{\partial V}\rd S\,
 \Pi_a^{ij}\hat n_{{\rm s},j},
 \label{eq:FPdef}\\
 {\cal F}_{J,a}^i&\equiv\epsilon^{ijk}\int_{\partial V}\rd S\,
 (x-X_{\rm NS})^j\Pi_a^{k\ell}\hat n_{{\rm s},\ell}.
 \label{eq:FJdef}
\end{align}
The conservation laws lead to
\begin{align}
 \dot{\bm P}_{\rm NS}&=-\sum_a\bm{\mathcal F}_{P,a},\nonumber\\
 \dot{\bm J}_{\rm NS}&=-\sum_a\bm{\mathcal F}_{J,a}
 -\dot{\bm X}_{\rm NS}\times\bm P_{\rm NS}.
 \label{eq:PJbalance}
\end{align}
The last term accounts for the motion of the angular-momentum origin. It does not contribute to the time derivative of the helicity because $\bm P_{\rm NS}\cdot(\dot{\bm X}_{\rm NS}\times\bm P_{\rm NS})=0$. We thus obtain the balance equation
\begin{align}
 \frac{\rd{\cal H}_{\rm sk}}{\rd t}
 &=-\bm J_{\rm NS}\cdot\sum_a\bm{\mathcal F}_{P,a}
 -\bm P_{\rm NS}\cdot\sum_a\bm{\mathcal F}_{J,a},
 \label{eq:Hskbalance}
\end{align}
which holds for any recoil mechanism. If the fluxes are evaluated on a surface outside the PNS, we must also account for changes in the momentum and angular momentum stored between this surface and the PNS boundary. In the stationary transfer model of Sec.~\ref{sec:transport}, radiation streams freely outside the source, and neither momentum nor angular momentum accumulates in this region.

Neglecting the initial recoil in the progenitor frame, we set $\langle{\cal H}_{\rm sk}(t_{\rm i})\rangle=0$. Taking an ensemble average of Eq.~\eqref{eq:Hskbalance} and integrating over the formation interval $[t_{\rm i},t_{\rm f}]$ yields
\begin{align}
 \langle{\cal H}_{\rm sk}^{\rm f}\rangle
 =-\sum_a\int_{t_{\rm i}}^{t_{\rm f}}\rd t\,
 \big[\langle\bm J_{\rm NS}\cdot\bm{\mathcal F}_{P,a}\rangle+\langle\bm P_{\rm NS}\cdot\bm{\mathcal F}_{J,a}\rangle\big].
 \label{eq:Hskintegrated}
\end{align}
Substituting Eqs.~\eqref{eq:JfromT} and \eqref{eq:FPdef}, the first correlation is expressed as
\begin{align}
 \langle\bm J_{\rm NS}\cdot\bm{\mathcal F}_{P,a}\rangle
 &=\epsilon^{ikl}\biggl\langle\int_{V_{\rm NS}}\rd^3 x\int_{\partial V}\rd S_y\nonumber\\
 &\quad\times(x-X_{\rm NS})^k T_{\rm NS}^{0l}(x)
 \Pi_a^{ij}(y)\hat n_{{\rm s},j}(y)\biggr\rangle.
 \label{eq:Hskcrosscorr}
\end{align}
The second term in Eq.~\eqref{eq:Hskintegrated} has a similar expression with the roles of momentum and angular momentum interchanged. Hence, the mean helicity depends on how the instantaneous fluxes correlate with the spin and momentum accumulated up to that time.

Each correlation in Eq.~\eqref{eq:Hskintegrated} is parity odd. If the full dynamics preserves parity and the initial ensemble is parity symmetric, both correlations vanish for every channel. If the initial magnetic geometry breaks parity, or the weak interaction drives the system away from a parity-symmetric state, ordinary fluid and gravitational stresses can also contribute to these correlations. 

\subsection{Recoil along a pre-existing spin}
\label{sec:preexisting}

We now compare the neutrino-induced contribution with the conventional picture of a magnetic recoil acting on a star that already has a spin $\bm J_0$. We assume a magnetic axis $\hat{\bm\mu}(t)$ with inclination $\alpha$ to $\hat{\bm J}_0$. If the magnetic pattern rotates about this spin axis at angular frequency $\Omega$, we can write
\begin{align}
 \hat{\bm\mu}(t)&=\cos\alpha\,\hat{\bm J}_0
 +\sin\alpha(\bm e_1\cos\Omega t+\bm e_2\sin\Omega t),
 \label{eq:rotpattern}
\end{align}
where $\bm e_1$ and $\bm e_2$ are orthogonal unit vectors perpendicular to $\hat{\bm J}_0$. We take the reaction force to be $\bm F_\chi(t)=F_B\hat{\bm\mu}(t)$ with constant signed amplitude $F_B$ for a time $\tau_{\rm kick}$. The parallel impulse is $\Delta P_\parallel=F_B\tau_{\rm kick}\cos\alpha$. For $\Delta P_\parallel\ne0$, integrating the transverse components gives the angle $\theta_{\rm ax}\in[0,\pi/2]$ between the recoil and the unoriented spin axis,
\begin{align}
 \tan\theta_{\rm ax}
 &{}=\frac{2|\sin(\Omega\tau_{\rm kick}/2)|}{\Omega\tau_{\rm kick}}|\tan\alpha|\nonumber\\
 &\leq\frac{2}{\Omega\tau_{\rm kick}}|\tan\alpha|.
 \label{eq:rotavg}
\end{align}
Therefore, rotational averaging~\cite{Lai:2000pk,Wang:2006zia} ensures spin-kick alignment for $\Omega\tau_{\rm kick}\gg 2|\tan\alpha|$.

For a given pre-existing spin $\bm J_0$, magnetic polarity reversal changes the sign of $\bm P_\chi$. Even if every kick is exactly parallel or antiparallel to the spin, $\langle\bm P_\chi\cdot\bm J_0\rangle$ vanishes when the magnetic field distribution is invariant under this reversal. In our mechanism, by contrast, both $\bm P_\chi$ and $\bm J_\chi$ reverse, so that $\langle\bm P_\chi\cdot\bm J_\chi\rangle$ need not vanish [see Eq.~\eqref{eq:ensemble}].

\section{Discussion and outlook}
\label{sec:discussion}

\subsection{Magnetic geometry and the origin of its handedness}

Our mechanism raises two related questions. How does a coherent magnetic field develop in the region where neutrinos decouple from matter? What could favor one sign of magnetic helicity across a population of newborn NSs? A coherent magnetic field may be inherited from the progenitor and amplified during gravitational collapse.
Alternatively, a dynamo driven by rotation and convection can generate large-scale magnetic fields, as demonstrated in multidimensional PNS simulations~\cite{Masada:2020dpy}.

The CPI offers a possible answer to both questions. It preferentially amplifies magnetic fields of one helicity~\cite{Akamatsu:2013pjd}, and the subsequent inverse cascade can transfer magnetic energy to larger scales, increasing the coherence length of the field~\cite{Masada:2018swb,Matsumoto:2022lyb}. The CPI and related instabilities have been proposed as mechanisms for generating strong magnetic fields in newborn NSs~\cite{Ohnishi:2014uea,Sigl:2015xva,Yamamoto:2015gzz,Dvornikov:2020qwx} (for a review, see Ref.~\cite{Kamada:2022nyt}). 
During core collapse, electron capture, ${\rm e}^-+{\rm p}\to{\rm n}+\nu_{\rm e}$, preferentially depletes left-handed electrons, generating a chiral imbalance that can drive the CPI. The efficiency of this mechanism depends on the competition between the generation of chiral imbalance and chirality flipping due to the finite electron mass~\cite{Grabowska:2014efa,Sen:2025mzk,Skoutnev:2026bwb,Harris:2026rcr}. Nonequilibrium neutrino transport can also drive the CPI through the effective chiral magnetic effect, even in the absence of an electron chiral imbalance~\cite{Matsumoto:2022lyb,Yamamoto:2022yva}.

The imprint of magnetic handedness on the spin and kick depends on the field geometry. In the homogeneous, optically thin limit, only the mutual helicity of the uniform and confined fields contributes to the neutrino-induced spin-kick helicity [Eq.~\eqref{eq:thin_relation}].
Recent 3D magnetothermal simulations of young NSs suggest that the CPI in the NS crust can amplify large-scale dipolar fields over several decades, even when the initial net magnetic helicity is negligible~\cite{Dehman:2025jsv,Dehman:2026oar}. A key open question is whether the inverse transfer of magnetic helicity to larger scales can establish a net linkage between poloidal and toroidal fluxes during the much earlier phase of intense neutrino emission from the PNS. 

\subsection{Numerical tests of the helicity relation}

Numerical simulations can test whether magnetic handedness is imprinted on the kick and spin of a newborn NS. Even when other mechanisms dominate the natal kick and spin, the direct magnetic response can be isolated by comparing two neutrino transport calculations with the same matter distribution and magnetic field, but opposite signs of $\eta_\chi$ in Eq.~\eqref{eq:opacity}. Such calculations can also be performed by post-processing a sequence of snapshots from an existing simulation.
From the resulting momenta $\bm P_\pm$ and angular momenta $\bm J_\pm$, we obtain at first order in the magnetic opacity correction,
\begin{align}
 \bm P_\chi&=\frac12(\bm P_+-\bm P_-),\nonumber\\
 \bm J_\chi&=\frac12(\bm J_+-\bm J_-).
 \label{eq:pairdiagnostic}
\end{align}
These differences must be taken before forming the scalar product, since $\bm P_\chi\cdot\bm J_\chi$
is even in $\eta_\chi$.

In the optically thin limit, Eq.~\eqref{eq:thin_toroidal} predicts that reversing only the toroidal field changes the signs of $H_{\rm rel}$ and ${\cal H}_{\rm sk}^{(\chi\chi)}$. Both helicities remain unchanged under $\bm B\to-\bm B$ or variations in the toroidal field profile at fixed $H_{\rm rel}$.
For toroidal fields of opposite signs in different layers, one can also test whether increasing $\tau$ can reverse ${\cal H}_{\rm sk}^{(\chi\chi)}$.

A natural next step is to investigate how feedback from the fluid and magnetic field affects the transfer of magnetic handedness to stellar motion. This requires fully coupled radiation-magnetohydrodynamic simulations incorporating the parity-violating magnetic correction to the neutrino collision term.

\subsection{Observational prospects for signed spin-kick correlations}

An intriguing observational question is whether NSs preferentially move along or opposite to their angular momentum. Even a 3D reconstruction of the spin axis and velocity, as achieved for PSR J0538+2817~\cite{Yao:2021}, does not by itself determine the sign of $h_{\rm sk}$. This requires additional information about the direction of rotation. Relating the observed correlations to natal conditions also requires accounting for the subsequent evolution of the spin and velocity.

The distinction between signed and unsigned correlations is particularly clear for a population with perfectly aligned spin and velocity axes. In this case, $A_2=1$, while $A_1$ measures the difference between the fractions of parallel and antiparallel kicks. Even a population with perfect axis alignment can exhibit a vanishing signed correlation.

The statistical sensitivity to a signed correlation can be estimated using Eq.~\eqref{eq:A1A2}. For an ideal sample of $N$ independent stars drawn from the same population, the sample mean $\widehat A_1=N^{-1}\sum_{i=1}^N h_{{\rm sk},i}$ has variance
\begin{align}
 \operatorname{Var}(\widehat A_1)
 =\frac{1}{N}\left(\frac{1+2A_2}{3}-A_1^2\right).
 \label{obs:variance}
\end{align}
For a strongly axis-aligned population ($A_2\simeq1$), the standard error of $\widehat A_1$ is approximately $1/\sqrt{N}$ under the null hypothesis of no signed correlation. Detecting a nonzero $A_1$ with an expected significance of $3\sigma$ requires $N\simeq9/A_1^2$ independent measurements. For illustration, $|A_1|=0.3$ and $0.1$ correspond to about $100$ and $900$ measurements, respectively. If the inferred spin direction is reversed with probability $p$ for each star, the expected signed correlation becomes $(1-2p)A_1$, while $A_2$ remains unchanged.

The magnitude of $A_1$ cannot be inferred from the neutrino-induced kick and spin of individual NSs alone. Although the estimates in Sec.~\ref{sec:magnitude} suggest that both can be sizable in strongly magnetized NSs, $A_1$ depends on how magnetic helicity and the neutrino response vary across the population, as well as on the contributions of other kick and spin mechanisms.  Simulations based on chiral radiation transport theory can help quantify this correlation.

\section{Conclusions}

We have shown that parity-violating neutrino transport can imprint the handedness of the internal magnetic field on the spin and kick of a newborn neutron star. Our main result is a direct connection between two measures of handedness, magnetic helicity and spin-kick helicity.

The physical origin of this connection is geometric. Through the same neutrino emission process, the poloidal field gives rise to a net recoil, while the toroidal field generates a torque. The way these two magnetic fluxes are linked determines whether the neutrino-induced kick points along or opposite to the neutrino-induced spin. In a homogeneous, optically thin sphere with a uniform poloidal field, we find that the neutrino-induced spin-kick helicity is directly proportional to the relative magnetic helicity, independently of the detailed profile of the axisymmetric toroidal field [Eq.~\eqref{eq:thin_toroidal}]. Reversing the entire magnetic field reverses both the recoil and spin, leaving their scalar product unchanged.

We have also extended this relation to more general magnetic field configurations [Eq.~\eqref{eq:thin_relation}] and to finite optical depth [Eq.~\eqref{eq:full_helicity}]. In the homogeneous sphere, neutrino absorption gives greater weight to the outer layers and can even reverse the sign of the spin-kick helicity if the magnetic handedness changes with radius.

An important implication is that the imprint of magnetic handedness can survive ensemble averaging, even when other mechanisms dominate the kick and spin of individual stars. If the background and mixed contributions vanish on average, the mean spin-kick helicity directly probes the relative magnetic helicity weighted by the neutrino response in the optically thin limit [Eq.~\eqref{eq:ensemble}]. This provides a possible observational signature of magnetic handedness that cannot be inferred from spin-kick axis alignment alone.

Whether the required magnetic geometry develops during the early cooling of a PNS and how efficiently neutrinos transfer its handedness to stellar motion remain open questions. The analytic relations derived here provide benchmarks for neutrino transport simulations and suggest concrete diagnostics for addressing these questions. In the longer term, signed spin-kick statistics may offer a new probe of magnetic handedness inside NSs.

\acknowledgments

We thank Kei Kotake, Youhei Masada, Jin Matsumoto, Tomoya Takiwaki, and Di-Lun Yang for useful discussions over the years.
The author is supported by JSPS KAKENHI Grant No.~JP24K00631 and No.~JP26K00698.
%\section*{AI Use Disclosure}
The author used ChatGPT (OpenAI) to assist in checking and improving the arguments in the original draft, preparing the figures, and editing the text. The author directed the use of this tool and checked all AI-assisted results.

\appendix

\section{Chiral neutrino transport and magnetic response}
\label{sec:chiral_transport}

\subsection{Kinetic equation and reaction rates}

We consider left-handed neutrinos propagating through matter in local thermal equilibrium in flat spacetime.%
\footnote{In curved spacetime, the spin-curvature coupling gives rise to an additional chirality-dependent term in the streaming operator~\cite{Yamamoto:2020zrs}.} 
The neutrino distribution function is denoted by $f(x,p)$, where $p^\mu=(E,E\hat{\bm n})$ is the neutrino four-momentum. The chiral radiation transport equation in an inertial frame is given by~\cite{Yamamoto:2020zrs,Yamamoto:2021hjs,Yamamoto:2023okm}
\begin{align}
 p^\mu\partial_\mu f
 &=(p\cdot u)\big[(1-f)R_{\rm e}-fR_{\rm a}\big],
 \label{eq:chiral_radiation}
\end{align}
where $u^\mu$ is the four-velocity of the matter. In this frame, the streaming term has the conventional form, while the emission and absorption rates $R_{\rm e}$ and $R_{\rm a}$ include quantum corrections associated with neutrino chirality. For stationary transport in matter at rest, $p^\mu\partial_\mu f=E\hat{\bm n}\cdot\bm\nabla f$ and $p\cdot u=E$, so Eq.~\eqref{eq:chiral_radiation} reduces to Eq.~\eqref{eq:transfer}.

The magnetic field $B^\mu$ and fluid vorticity $\omega^\mu$ give rise to spin-dependent corrections to these rates. These four-vectors are defined by
\begin{align}
 B^\mu&=\frac12\epsilon^{\mu\nu\alpha\beta}u_\nu F_{\alpha\beta},\nonumber\\
 \omega^\mu&=\frac12\epsilon^{\mu\nu\alpha\beta}u_\nu\partial_\alpha u_\beta,
 \label{eq:Bomega}
\end{align}
where $F_{\alpha\beta}$ is the electromagnetic field strength. Because weak interactions violate parity, the rates may contain the pseudoscalars $p_\mu B^\mu$ and $p_\mu\omega^\mu$. To first order in these fields, we write
\begin{align}
 R_{\rm e,a}&=R_{\rm e,a}^{(0)}
 +(p\cdot B)R_{\rm e,a}^{(B)}
 +(p\cdot\omega)R_{\rm e,a}^{(\omega)}.
 \label{eq:Rea_decomp}
\end{align}
In the matter rest frame, $p\cdot B=-E\hat{\bm n}\cdot\bm B$, which accounts for the angular dependence in Eq.~\eqref{eq:opacity}.

For illustration, we consider the process $\nu_{\rm e}+{\rm n}\leftrightarrow {\rm p}+{\rm e}^-$ and use the quasi-isoenergetic, nonrelativistic nucleon approximation, which neglects nucleon magnetic moments in this contribution. We also neglect the electron mass and the neutron-proton mass difference here, although we retain the latter in Eq.~\eqref{eq:AL_asymmetry}. The neutron and proton number densities are denoted by $n_{\rm n}$ and $n_{\rm p}$, their chemical potentials by $\mu_{\rm n}$ and $\mu_{\rm p}$, the inverse matter temperature by $\beta=1/T$, and the equilibrium electron distribution function by $f^{({\rm e})}=[\re^{\beta(E-\mu_{\rm e})}+1]^{-1}$, where $\mu_{\rm e}$ is the electron chemical potential. The Fermi constant is $G_{\rm F}$ and $C=g_{\rm V}^2+3g_{\rm A}^2$, with vector and axial-vector weak couplings $g_{\rm V}$ and $g_{\rm A}$. 
At leading order in $E/m_{\rm N}$, the parity-even rates are proportional to the factors~\cite{Reddy:1997yr}
\begin{align}
 Q_{\rm e}&\equiv f^{({\rm e})}
 \frac{n_{\rm p}-n_{\rm n}}{1-\re^{\beta(\mu_{\rm n}-\mu_{\rm p})}},\nonumber\\
 Q_{\rm a}&\equiv(1-f^{({\rm e})})
 \frac{n_{\rm n}-n_{\rm p}}{1-\re^{\beta(\mu_{\rm p}-\mu_{\rm n})}}.
 \label{eq:rate_Q}
\end{align}
Including nucleon recoil corrections, the rates and magnetic coefficients are~\cite{Yamamoto:2021hjs} 
\begin{align}
 R_{\rm e,a}^{(0)}&\simeq\frac{CG_{\rm F}^2E^2}{\pi}\left(1-\frac{3E}{m_{\rm N}}\right)Q_{\rm e,a},\nonumber\\
 R_{\rm e,a}^{(B)}&\simeq\frac{eCG_{\rm F}^2}{2\pi m_{\rm N}}
 \left(1-\frac{8E}{3m_{\rm N}}\right)Q_{\rm e,a}.
 \label{eq:RB_rates}
\end{align}
Both emission and absorption have the same leading ratio $R^{(B)}/R^{(0)}\simeq e/(2m_{\rm N}E^2)$, which preserves their equilibrium ratio at this order. In fact, $Q_{\rm e}/Q_{\rm a}=\re^{-\beta(E-\mu_{\nu_{\rm e}})}$ with $\mu_{\nu_{\rm e}}=\mu_{\rm e}+\mu_{\rm p}-\mu_{\rm n}$, as required by detailed balance. Using $p_\mu B^\mu=-E\hat{\bm n}\cdot\bm B$, we recover the coefficient $\eta_{\rm rec}$ in Eq.~\eqref{eq:recoilcoefficient}. The factor $1/m_{\rm N}$ explains why this magnetic contribution is small. Other magnetic corrections to the same reaction and other weak processes, including antineutrinos, are necessary for a complete quantitative calculation.

\subsection{Neutrino number current and energy-momentum tensor}

Neutrino chirality also modifies the expressions for the number current and energy-momentum tensor in terms of the distribution function $f$. We define the spin tensor by~\cite{Chen:2015gta}
\begin{align}
 S^{\mu\nu}=\frac{\epsilon^{\mu\nu\alpha\beta}p_\alpha n_\beta}
 {2p\cdot n},
 \label{eq:spin_tensor}
\end{align}
where $n^\mu$ is a timelike unit vector that specifies the spin basis.%
\footnote{The four-vector $n^\mu$ should not be confused with the neutrino propagation direction $\hat{\bm n}$.}
We choose $n^\mu=(1,\bm 0)$ in a local inertial frame, so $E=p\cdot n$. For left-handed neutrinos, the number current and energy-momentum tensor are~\cite{Yamamoto:2020zrs,Yamamoto:2021hjs}
\begin{align}
 j^\mu&=\int\frac{\rd^3p}{(2\pi)^3E}
 (p^\mu-S^{\mu\nu}\mathcal D_\nu)f,\nonumber\\
 T^{\mu\nu}&=\int\frac{\rd^3p}{(2\pi)^3E}
 \left[p^\mu p^\nu-\frac12
 (p^\mu S^{\nu\rho}+p^\nu S^{\mu\rho})\mathcal D_\rho\right]f,
 \label{eq:Tmunu}
\end{align}
where $\mathcal D_\rho f=\partial_\rho f-\mathcal C_\rho[f]$ and $\mathcal C_\rho$ is the vector collision kernel. The spin contributions in Eq.~\eqref{eq:Tmunu} cannot be captured by modifying the neutrino opacity alone.

For a locally isotropic background, the magnetic correction to the neutrino energy flux is given by
\begin{align}
 \delta T_{B}^{i0}=\kappa_B B^i,
 \label{eq:localTB}
\end{align}
where $\kappa_B$ is a pseudoscalar that depends on the neutrino distributions and matter properties.
In the near-equilibrium expansion of Ref.~\cite{Yamamoto:2021hjs}, fluid velocity gradients induce a departure from equilibrium of order $\ell_{\rm mfp}|\bm\nabla\bm v|$. Using Eq.~\eqref{eq:RB_rates}, we obtain
\begin{align}
 \frac{|\kappa_B|B}{\epsilon_\nu}
 \sim\frac{eB}{m_{\rm N}E}\ell_{\rm mfp}|\bm\nabla\bm v|
 \sim\frac{eB}{m_{\rm N}E}\frac{\ell_{\rm mfp}}{L}U,
 \label{eq:JB_near_eq}
\end{align}
where $\epsilon_\nu$ is the local neutrino energy density, $U$ is the characteristic fluid velocity, and $L\gg\ell_{\rm mfp}$ is the characteristic length scale of the velocity gradients.

The local momentum density alone cannot determine the kick. In Sec.~\ref{sec:transport}, we calculate the net momentum carried away by escaping neutrinos by solving the transfer equation in a homogeneous sphere at arbitrary absorption optical depth.

\section{Nucleon Zeeman shifts in neutrino absorption}
\label{app:zeeman}

We derive the contributions of nucleon Zeeman shifts to the absorption asymmetries in Eq.~\eqref{eq:AL_asymmetry}. For each nucleon $j={\rm n},{\rm p}$, we use $s_j=\pm1$ to label the spin states parallel and antiparallel to $\bm B$, respectively. The corresponding Zeeman energy is $-s_jh_j$, where $h_j=\mu_j^{\rm mag}B$. By energy conservation, the shifts in the electron and positron energies are $\delta E_\pm=\pm(s_{\rm p}h_{\rm p}-s_{\rm n}h_{\rm n})$, where the signs $\pm$ correspond to $\nu_{\rm e}$ and $\bar\nu_{\rm e}$ absorption, respectively.

Since $\delta E_\pm$ are linear in $B$, we average them over nucleon spins using the transition probabilities at $B=0$. To leading order in $1/m_{\rm N}$, the nucleon weak current consists of the vector charge and the spatial components of the axial current. The spin dependence of the transition amplitude is given by $g_{\rm V}\mp g_{\rm A}\bm\sigma_{\rm N}\cdot\bm\sigma_\ell$, where the Pauli matrices act on the nucleon and lepton spins. For incidence along $\bm B=B\hat{\bm z}$, the nonflip amplitudes are $g_{\rm V}+g_{\rm A}$ and $g_{\rm V}-g_{\rm A}$ for nucleon spin up and down, respectively. 
The transverse spin coupling $\sigma_{\rm N}^x\sigma_\ell^x+\sigma_{\rm N}^y\sigma_\ell^y$ exchanges antiparallel nucleon and lepton spins.  Because of their opposite helicities, $\nu_{\rm e}$ and $\bar\nu_{\rm e}$ induce the spin flips $\mathrm{n}_\uparrow\to\mathrm{p}_\downarrow$ and $\mathrm{p}_\downarrow\to\mathrm{n}_\uparrow$ with amplitudes $-2g_{\rm A}$ and $+2g_{\rm A}$, respectively.

After integrating over the outgoing lepton direction, we normalize the squared spin amplitudes by their sum, $2C$. This gives the same spin weights for $\nu_{\rm e}$ and $\bar\nu_{\rm e}$ absorption,
\begin{align}
 W=\frac{1}{2C}
 \begin{pmatrix}
 (g_{\rm V}+g_{\rm A})^2 & 4g_{\rm A}^2\\
 0 & (g_{\rm V}-g_{\rm A})^2
 \end{pmatrix},
\end{align}
where the rows and columns label neutron and proton spin states, respectively, in the order $(\uparrow,\downarrow)$. Using these weights and Eq.~\eqref{eq:polarizationcoefficient}, we find $\langle s_{\rm n}h_{\rm n}\rangle=Tq_{\rm n}$ and $\langle s_{\rm p}h_{\rm p}\rangle=-Tq_{\rm p}$. Hence, $\langle\delta E_\pm\rangle=\mp T(q_{\rm n}+q_{\rm p})$.

The Zeeman shifts modify the absorption rates by changing the energy $E_\ell$ of the outgoing charged lepton. In the static nucleon limit, the squared matrix element is proportional to $E_\ell$ for an ultrarelativistic lepton, canceling the energy dependence of the factor $1/(2E_\ell)$ in the Lorentz-invariant phase-space measure. Since $\rd^3p_\ell=E_\ell^2\rd E_\ell\rd\Omega_\ell$, the energy-dependent factor in the absorption rate, including final-state Pauli blocking, is ${\cal F}(E_\ell)\equiv E_\ell^2[1-f_\ell(E_\ell)]$, where $f_\ell$ is the Fermi-Dirac distribution of the charged lepton.

A small energy shift $\delta E_\ell$ changes this factor by
\begin{align}
 \frac{\delta{\cal F}}{{\cal F}}
 =\left[\frac{2}{E_\ell}+\frac{f_\ell(E_\ell)}{T}\right]\delta E_\ell.
\end{align}
Averaging over the nucleon spin states with the weights $W$, we obtain the Zeeman contributions to $a_\pm$,
\begin{align}
 \delta a_\pm^{\rm Z}
 &=\left[\frac{2}{E_\pm}+\frac{f_{{\rm e}^\mp}(E_\pm)}{T}\right]
 \langle\delta E_\pm\rangle\nonumber\\
 &=\mp(q_{\rm n}+q_{\rm p})
 \left[\frac{2T}{E_\pm}+f_{{\rm e}^\mp}(E_\pm)\right].
\end{align}
Neglecting final-state Pauli blocking yields the last terms in Eq.~\eqref{eq:AL_asymmetry}.

\bibliography{spin-kick}
\end{document}